\documentclass[11pt,a4paper]{article}
\pdfoutput=1
\usepackage{jheppub}
\usepackage[T1]{fontenc}
\usepackage{lmodern}
\usepackage{mathrsfs,microtype}
\hypersetup{colorlinks=true,allcolors=black,
pdftitle={Exact magnetically charged black holes in visible-hidden nonlinear electrodynamics with curvature couplings},
pdfauthor={Hassan Hassanabadi},
pdfsubject={Exact magnetic solution, effective energy-momentum tensor, extremality, and Wald entropy}}
\newcommand{\dd}{\mathrm d}
\newcommand{\Lg}{\mathcal L_g}
\newcommand{\Lc}{\mathcal L_c}
\newcommand{\HH}{\mathcal H}
\newcommand{\Teff}{T^{\mathrm{eff}}}
\newcommand{\OO}{\mathcal O}
\newcommand{\MADM}{M_{\mathrm{ADM}}}

\newcommand{\numMe}{0.504938}
\newcommand{\numMg}{0.377849}

\newcommand{\numrplus}{1.86606}
\newcommand{\numTh}{0.0395862}
\newcommand{\numSw}{10.9395}
\newcommand{\numMeVisible}{0.503011}
\newcommand{\numrminusCompare}{0.513247}
\newcommand{\numrplusCompare}{0.564282}
\newcommand{\numzetacrit}{0.127317}
\newcommand{\numrecrit}{0.539693}
\newcommand{\numMgsmooth}{0.671922}
\newcommand{\numrminussmooth}{0.222761}
\newcommand{\numrplussmooth}{1.12084}

\title{Exact magnetically charged black holes\\
in visible--hidden nonlinear electrodynamics\\
with curvature couplings}
\author{Hassan Hassanabadi}
\affiliation{Physics Department, California State University, Fresno, CA 93740, USA}
\emailAdd{hassanhassanabadi@mail.fresnostate.edu}

\abstract{We construct an exact magnetic solution of Einstein gravity coupled to kinetically mixed visible and hidden Abelian fields, rational nonlinear electrodynamics, and a known quartic curvature--gauge interaction. The static, spherically symmetric metric has a Gauss hypergeometric lapse with an independent total mass. The mixed nonlinear interaction makes the horizon structure sensitive to the visible--hidden magnetic charge distribution, even at fixed total mass, combined quadratic charge, and couplings. For positive nonlinear and curvature couplings, algebraic curvature invariants remain bounded and vanish at the center, although a higher-derivative curvature scalar diverges on the generic mass branch. Imposing a mass relation yields a smooth local metric center, with black-hole horizons for an explicit parameter choice. Sufficient inequalities establish all four standard effective energy conditions throughout the exteriors of two benchmark black holes, despite interior null-energy violation. The Wald entropy satisfies the first law for variations of the independent mass at fixed charges and couplings. A smooth gauge-field completion requires additional structure, and coupled perturbative stability remains unresolved.}


\begin{document}
\maketitle
\flushbottom

\section{Introduction}
\label{sec:introduction}

Magnetic nonlinear electrodynamics (NED) provides charged geometries with bounded algebraic curvature, including the nonlinear interpretation of the Bardeen metric and magnetic solutions with a Maxwell weak-field limit~\cite{AyonBeato2000,Bronnikov2001}. Their horizon thermodynamics tests consistency between an action and its solutions~\cite{Bekenstein1973,Hawking1975}.

An additional Abelian gauge symmetry gives a simple setting for visible--hidden interactions. Fields neutral under the Standard Model may couple to an independent gauge field, commonly called a dark photon~\cite{Fabbrichesi2020}. Two Abelian field strengths admit a gauge-invariant quadratic kinetic-mixing operator~\cite{Holdom1986}, which can be generated by heavy states carrying both charges~\cite{Dienes1997}. Here both gauge symmetries are unbroken and the background carries two magnetic fluxes. These gauge fields have stress outside a horizon without describing a particle halo or a material fluid. The visible and hidden directions are defined in a field basis tied to their possible matter couplings; diagonalizing the quadratic kinetic matrix alone does not specify those couplings~\cite{Holdom1986,Fabbrichesi2020}.

Black-hole mechanics, mass formulae, and staticity conditions have been investigated in Einstein--Maxwell theory with a kinetically mixed auxiliary Abelian field~\cite{RogatkoWojnar2018,Rogatko2020}. Related work treats uniqueness of magnetized static solutions, stationary axisymmetric configurations, and angular momentum in electric-charge--magnetic-monopole systems~\cite{Rogatko2023,Rogatko2024,Rogatko2026}. Beyond this quadratic setting, integrating out charged matter produces nonlinear photon interactions and mixed gauge operators~\cite{McDermott2018}. Two-field Born--Infeld theories further illustrate that a shared quadratic limit allows distinct higher-order interactions~\cite{Ferrara2016}.

Regular magnetic solutions of single-field rational NED, together with their thermodynamics, optical properties, and anti-de Sitter extensions, have been studied in refs.~\cite{Ma2015,Kruglov2020,Kruglov2022}. In the minimally coupled regular branch, the asymptotic mass equals the integrated field-energy scale; an additional Schwarzschild integration constant generally restores a central curvature singularity. An independent mass and a fixed-charge Reissner--Nordstr\"om limit therefore require an explicit examination of central regularity.

Einstein--Yang--Mills (EYM) theory couples gravity to non-Abelian gauge fields and admits self-gravitating solitons and colored black holes~\cite{BartnikMcKinnon1988,Bizon1990}. Nonminimal EYM models supplement the gauge action with interactions linear in curvature and quadratic in Yang--Mills field strengths. For magnetic Wu--Yang configurations, these models admit exact monopole and black-hole solutions, including families with bounded algebraic curvature invariants and different horizon structures~\cite{BalakinZayats2007,Balakin2016,BalakinLemosZayats2016}. Related three-parameter Abelian curvature--gauge models have also been studied in nonminimal Einstein--Maxwell theory~\cite{BalakinBochkarevLemos2008}.

Curvature--electromagnetic operators arise in the low-energy photon effective action of QED on curved backgrounds~\cite{Drummond1980}. Weyl-corrected Einstein--Maxwell theory retains an Abelian gauge field and selects the coupling $\beta\mathcal C_{\mu\nu\rho\sigma}F^{\mu\nu}F^{\rho\sigma}$, where $\mathcal C_{\mu\nu\rho\sigma}$ is the Weyl tensor and $\beta$ is a constant. Its effects have been studied in holographic transport~\cite{RitzWard2009}, perturbative charged-black-hole constructions~\cite{ChenJing2014}, holographic thermalization~\cite{DeyMahapatraSarkar2016Thermalization}, black-hole thermodynamics and entanglement entropy~\cite{DeyMahapatraSarkar2016Entropy}, and phase transitions and scalar quasinormal modes~\cite{Mahapatra2016}.

Higher-derivative Einstein--Maxwell constructions~\cite{Cano2021} show how curvature--gauge interactions can change the relation between central behavior and asymptotic mass. Recent restrictions on nonminimally coupled electromagnetic models also emphasize the importance of the operator content~\cite{Bokulic2026}. Electromagnetic quasitopological gravities provide a framework in which selected curvature--electromagnetic interactions admit explicitly integrable magnetic equations~\cite{CanoMurcia2020}. The selected curvature operator is quartic in field strengths, unlike the quadratic operators in the preceding EYM and Weyl--Maxwell models. Rewriting it in terms of the Weyl tensor produces a field-dependent Weyl--gauge coefficient together with additional Ricci interactions. Neither the non-Abelian EYM action nor the standard constant-coupling Weyl--Maxwell action is therefore obtained by a nontrivial choice of our parameters.

We combine rational NED with a visible--hidden gauge sector and the known quartic curvature--gauge interaction to determine how magnetic charge composition affects central regularity, horizon structure, and Wald thermodynamics at fixed combined quadratic charge. The quadratic gauge and single-field rational-NED limits, discussed in section~\ref{sec:solution}, provide checks on this construction.

We distinguish bounded algebraic curvature from central smoothness and effective energy inequalities from propagation stability. Causality results for minimally coupled NED~\cite{Russo2024} do not directly settle the coupled perturbations, and the curvature interaction requires entropy to be evaluated from the full action~\cite{Wald1993,Iyer1994}.

The paper is organized as follows. Section~\ref{sec:model} introduces the covariant action and effective energy--momentum tensor and derives the magnetic field equations. Section~\ref{sec:solution} presents the exact geometry, its mass interpretation, and its limiting cases. Section~\ref{sec:horizons} analyzes horizons and Wald thermodynamics. Section~\ref{sec:energy} tests the effective energy conditions, and section~\ref{sec:conclusion} summarizes the results and remaining questions.

\section{Covariant model and magnetic field equations}
\label{sec:model}

We use signature $(-,+,+,+)$, $G=c=\hbar=k_B=1$, and the curvature convention $R^\rho{}_{\sigma\mu\nu}=\partial_\mu\Gamma^\rho_{\nu\sigma}-\partial_\nu\Gamma^\rho_{\mu\sigma}+\Gamma^\rho_{\mu\kappa}\Gamma^\kappa_{\nu\sigma}-\Gamma^\rho_{\nu\kappa}\Gamma^\kappa_{\mu\sigma}$, with $R_{\sigma\nu}=R^\rho{}_{\sigma\rho\nu}$. The field strengths of the visible and hidden potentials are $F_{\mu\nu}=2\nabla_{[\mu}A_{\nu]}$ and $B_{\mu\nu}=2\nabla_{[\mu}A^d_{\nu]}$. Their quadratic invariants are
\begin{equation}
X=F_{\mu\nu}F^{\mu\nu},\qquad
Y=B_{\mu\nu}B^{\mu\nu},\qquad
Z=F_{\mu\nu}B^{\mu\nu},\qquad W=X+Y+\alpha Z.
\label{eq:invariants}
\end{equation}
Here $\alpha$ is the kinetic-mixing parameter. With $F^1=F$ and $F^2=B$, define $h_{11}=h_{22}=1$ and $h_{12}=h_{21}=\alpha/2$, so that $W=h_{IJ}F^I_{\mu\nu}F^{J\mu\nu}$. We restrict $|\alpha|<2$ to make the quadratic kinetic matrix positive definite.

The two curvature contractions used below are $\mathcal K^{\mu\nu}=h_{IJ}F^{I\mu\beta}F^{J\nu}{}_{\beta}$ and $\mathcal P^{\mu\nu\rho\sigma}=h_{IJ}F^{I\mu\nu}F^{J\rho\sigma}$. The total bulk action is
\begin{equation}
I=\frac1{16\pi}\int\dd^4x\,\sqrt{-g}\,[R+\Lg+\Lc],
\qquad R=g^{\mu\nu}R_{\mu\nu}.
\label{eq:action}
\end{equation}
We choose the gauge Lagrangian:
\begin{equation}
\Lg=-\frac{W}{4(1+\gamma W)}
-\frac{\varepsilon\gamma XY}{4(1+\gamma W)^3}.
\label{eq:gaugeL}
\end{equation}
We take $\gamma>0$, $\varepsilon\ge0$, and choose the following nonminimal term:
\begin{equation}
\Lc=\frac{\lambda W}{4}
\left[-RW+16R_{\mu\nu}\mathcal K^{\mu\nu}
-28R_{\mu\nu\rho\sigma}\mathcal P^{\mu\nu\rho\sigma}\right],
\qquad \lambda>0.
\label{eq:curvatureL}
\end{equation}
The dimensions are $[W]=L^{-2}$, $[\gamma]=L^2$, and $[\lambda]=L^4$; $\alpha$ and $\varepsilon$ are dimensionless. The identity $-W/[4(1+\gamma W)]=-W/4+\gamma W^2/[4(1+\gamma W)]$ separates the quadratic gauge terms from the rational correction. The visible, hidden, and kinetic-mixing terms are respectively $-X/4$, $-Y/4$, and $-\alpha Z/4$.

The first term in eq.~\eqref{eq:gaugeL} has the Maxwell weak-field limit and saturates at a finite value for large positive $W$, as in rational NED~\cite{Ma2015,Kruglov2020,Kruglov2022}. The second term is an independent visible--hidden interaction. On a magnetic monopole background, $X,Y,W$ scale as $r^{-4}$; hence $XY/(1+\gamma W)^3$ scales as $r^4$ at the center. The cubic denominator is the lowest integer denominator power that makes this added gauge term vanish there. This choice preserves the finite limiting gauge density and exact integration. It is not fixed by a microscopic matching calculation.

At weak fields, the gauge Lagrangian becomes $\Lg=-W/4+\gamma(W^2-\varepsilon XY)/4+\OO(\gamma^2)$ at fixed invariants. For $\alpha=0$, the quartic correction is $\gamma[X^2+Y^2+(2-\varepsilon)XY]/4$. Thus vanishing quadratic mixing does not remove the nonlinear interaction. The value $\varepsilon=2$ cancels only this leading quartic cross term. This expansion identifies the leading operators; the solution below uses the unexpanded action.

The curvature interaction in eq.~\eqref{eq:curvatureL} extends a known quartic electromagnetic quasitopological interaction to the visible--hidden gauge system. In the single-field limit it satisfies $\Lc=\lambda(5\mathcal L^{(a)}_{1,2}-2\mathcal L^{(b)}_{1,2})/4$, where $\mathcal L^{(a)}_{1,2}$ and $\mathcal L^{(b)}_{1,2}$ are the densities defined in eqs.~(4.2)--(4.3) of ref.~\cite{CanoMurcia2020}. This identity fixes the coefficient ratio $(-1,16,-28)$. We treat the action as a classical phenomenological model without a specified ultraviolet completion.

Variation of eq.~\eqref{eq:action} with respect to the two gauge potentials gives the covariant equations $\nabla_\mu\mathcal D_I^{\mu\nu}=0$, where $\mathcal D_I^{\mu\nu}=-2\partial(\Lg+\Lc)/\partial F^I_{\mu\nu}$, together with the Bianchi identities. Metric variation, with the covariant field strengths held fixed, gives
\begin{equation}
G_{\mu\nu}=\Teff_{\mu\nu}
=\Teff_{g\,\mu\nu}+\Teff_{c\,\mu\nu}.
\label{eq:Einstein}
\end{equation}
Each contribution is defined by $\Teff_{i\,\mu\nu}=-(-g)^{-1/2}\delta[\sqrt{-g}\,\mathcal L_i]/\delta g^{\mu\nu}$ for $i=g,c$. The common action prefactor in eq.~\eqref{eq:action} fixes this normalization; no additional factor of $8\pi$ enters eq.~\eqref{eq:Einstein}. Using the gauge Lagrangian in eq.~\eqref{eq:gaugeL}, its algebraic contribution is
\begin{equation}
\Teff_{g\,\mu\nu}=\frac12g_{\mu\nu}\Lg
-2\mathcal L_{g,X}F_{\mu\rho}F_\nu{}^\rho
-2\mathcal L_{g,Y}B_{\mu\rho}B_\nu{}^\rho
-2\mathcal L_{g,Z}F_{(\mu|\rho|}B_{\nu)}{}^\rho.
\label{eq:Tg}
\end{equation}
Subscripts $X,Y,Z$ denote partial derivatives at fixed remaining invariants, and parentheses denote symmetrization with weight $1/2$. For $u=1+\gamma W$ and $q_g=-1/(4u^2)+3\varepsilon\gamma^2XY/(4u^4)$, these derivatives are $\mathcal L_{g,X}=q_g-\varepsilon\gamma Y/(4u^3)$, $\mathcal L_{g,Y}=q_g-\varepsilon\gamma X/(4u^3)$, and $\mathcal L_{g,Z}=\alpha q_g$. When $\gamma=\lambda=0$, eq.~\eqref{eq:Tg} reduces to $\Teff_{\mu\nu}=\mathcal K_{\mu\nu}/2-g_{\mu\nu}W/8$.

For the curvature sector, define $\mathcal D_{cI}^{\mu\nu}=-2\partial\Lc/\partial F^I_{\mu\nu}$ and the curvature response $\Pi^{\mu\nu\rho\sigma}=\partial\Lc/\partial R_{\mu\nu\rho\sigma}$. The local covariant variation~\cite{Iyer1994}, specialized to a Lagrangian algebraic in the field strengths and Riemann tensor, gives
\begin{equation}
\begin{aligned}
\Teff_{c\,\mu\nu}={}&\frac12g_{\mu\nu}\Lc
+\frac12\sum_I\mathcal D_{cI\,(\mu}{}^\rho F^I_{\nu)\rho}\\
&-\Pi_{(\mu}{}^{\alpha\beta\gamma}R_{\nu)\alpha\beta\gamma}
+2\nabla^\alpha\nabla^\beta\Pi_{(\mu|\alpha\beta|\nu)}.
\end{aligned}
\label{eq:Tc}
\end{equation}
For the coupling in eq.~\eqref{eq:curvatureL}, the response is
\begin{equation}
\begin{aligned}
\Pi^{\mu\nu\rho\sigma}={}&-\frac{\lambda W^2}{4}g^{\mu[\rho}g^{\sigma]\nu}
-7\lambda W\widehat{\mathcal P}^{\mu\nu\rho\sigma}\\
&+\lambda W\left(g^{\mu\rho}\mathcal K^{\nu\sigma}
-g^{\mu\sigma}\mathcal K^{\nu\rho}
-g^{\nu\rho}\mathcal K^{\mu\sigma}
+g^{\nu\sigma}\mathcal K^{\mu\rho}\right).
\end{aligned}
\label{eq:Pi}
\end{equation}
The Riemann derivative holds the metric and covariant field strengths fixed and respects the algebraic Riemann symmetries. Accordingly, $\widehat{\mathcal P}^{\mu\nu\rho\sigma}=\mathcal P^{\mu\nu\rho\sigma}-\mathcal P^{[\mu\nu\rho\sigma]}$; its contraction with the Riemann tensor equals that of $\mathcal P$. On the purely magnetic background below, the four-index antisymmetrization vanishes. The full source is covariantly conserved when the gauge equations hold.

For coordinates $x^\mu=(t,r,\theta,\phi)$, we choose the purely magnetic monopole potentials on a northern gauge patch~\cite{Bronnikov2001,Ma2015}:
\begin{equation}
A_\mu=\bigl(0,0,0,P(1-\cos\theta)\bigr),
\qquad
A^d_\mu=\bigl(0,0,0,P_d(1-\cos\theta)\bigr).
\label{eq:magnetic}
\end{equation}
Their only nonzero independent field-strength components are $F_{\theta\phi}=P\sin\theta$ and $B_{\theta\phi}=P_d\sin\theta$.
The fluxes are $P=(4\pi)^{-1}\int_{S^2}F$ and $P_d=(4\pi)^{-1}\int_{S^2}B$, with potentials defined in monopole patches. Both electric charges vanish. All constitutive tensors have only angular components on this background, so their angular divergence vanishes; the magnetic configuration solves the gauge equations for $r>0$. The background invariants are $X=2P^2/r^4$, $Y=2P_d^2/r^4$, and $Z=2PP_d/r^4$.

The useful combinations are
\begin{equation}
C=P^2+P_d^2+\alpha PP_d,\qquad
\ell^4=2\gamma C,\qquad
b=3\lambda C^2,\qquad
\zeta=\frac{\varepsilon P^2P_d^2}{C^2}.
\label{eq:scales}
\end{equation}
For nonzero magnetic flux, $C>0$ and $W=2C/r^4$. The scale $b$ has dimensions $L^8$. The charge definitions and $|\alpha|<2$ also imply $0\le\zeta\le\varepsilon/(2-|\alpha|)^2$, since $C\ge(2-|\alpha|)|PP_d|$.

We vary the two-function ansatz
\begin{equation}
\dd s^2=-\sigma(r)^2 f(r)\,\dd t^2+\frac{\dd r^2}{f(r)}+r^2\dd\Omega^2,
\qquad f(r)=1-\frac{2m(r)}r.
\label{eq:twofunction}
\end{equation}
For the magnetic fields in eq.~\eqref{eq:magnetic}, the curvature contractions in eq.~\eqref{eq:curvatureL} obey $R_{\mu\nu}\mathcal K^{\mu\nu}=W R^\theta{}_{\theta}$ and $R_{\mu\nu\rho\sigma}\mathcal P^{\mu\nu\rho\sigma}=2W(1-f)/r^2$. Substituting the source tensors in eqs.~\eqref{eq:Tg}--\eqref{eq:Pi} into eq.~\eqref{eq:Einstein} before fixing $\sigma$ gives $(1+b/r^8)\sigma'=0$ from the difference of the time and radial equations. Its positive prefactor and the time normalization at infinity imply $\sigma=1$.

The remaining temporal equation takes the total-derivative form
\begin{equation}
\left[\left(1+\frac b{r^8}\right)m(r)\right]'
=\frac{r^2}{2}\rho_g(r).
\label{eq:master}
\end{equation}
This total derivative follows from the magnetic quasitopological interaction~\cite{CanoMurcia2020}. Both metric functions must be varied independently before setting $\sigma=1$; fixing $\sigma$ in the action would discard an independent metric equation.

Using the fields in eq.~\eqref{eq:magnetic}, the temporal component of eq.~\eqref{eq:Tg} gives $\rho_g=-\Lg/2$. With eqs.~\eqref{eq:gaugeL} and~\eqref{eq:scales}, this becomes
\begin{equation}
\rho_g(r)=\frac{C}{4(r^4+\ell^4)}
+\frac{\varepsilon\gamma P^2P_d^2r^4}{2(r^4+\ell^4)^3}.
\label{eq:rhog}
\end{equation}
It is positive and tends to $1/(8\gamma)$ at the center. It is not the full effective density once $\Lc$ is present. The angular Einstein equation follows from the remaining equations and covariant conservation for $r>0$.

\section{Exact geometry, mass, and limiting cases}
\label{sec:solution}

Define $\mu=(1+b/r^8)m$ and impose $\mu(\infty)=\MADM$. Here $\MADM$ denotes the Arnowitt--Deser--Misner (ADM) mass, representing the total gravitational mass measured at spatial infinity~\cite{ADM1962}.

Integrating eq.~\eqref{eq:master} introduces the normalized function
\begin{equation}
\HH(x)=\frac{2\sqrt2\,x^3}{3\pi}\,
{}_2F_1\!\left(1,\frac34;\frac74;-x^4\right).
\label{eq:H}
\end{equation}
Here ${}_2F_1$ is the Gauss hypergeometric function. For $x\ge0$, $\HH$ is real, increases monotonically, and satisfies $\HH(0)=0$ and $\HH(\infty)=1$.

The integrated gauge-energy scale, including the mixed contribution through $\zeta$ in eq.~\eqref{eq:scales}, is $M_g=\pi C(1+3\zeta/32)/(16\sqrt2\,\ell)=\tfrac12\int_0^\infty x^2\rho_g(x)\,\dd x$.

Integrating eq.~\eqref{eq:master} from the center gives $\mu(r)=M_0+\tfrac12\int_0^r x^2\rho_g(x)\,\dd x$, where $M_0=\lim_{r\to0}\mu(r)$. Hence $\MADM=M_0+M_g$. The parameter $M_0$ is the remaining integration constant, not a separately specified material rest mass: the action in eq.~\eqref{eq:action} contains no additional matter Lagrangian. For $b>0$, $m(0)=0$ even when $M_0\ne0$, because $\mu$ and $m$ differ.

Using eqs.~\eqref{eq:rhog} and~\eqref{eq:H} in eq.~\eqref{eq:master} gives
\begin{equation}
\mu(r)=\MADM-M_g[1-\HH(r/\ell)]
-\frac{\zeta Cr^3(\ell^4-3r^4)}{256(r^4+\ell^4)^2}.
\label{eq:mu}
\end{equation}
Substituting eq.~\eqref{eq:mu} into $m=r^8\mu/(r^8+b)$ gives the lapse for the metric in eq.~\eqref{eq:twofunction}, with $\sigma=1$:
\begin{equation}
\begin{aligned}
f(r)={}&1-\frac{2\MADM r^7}{r^8+b}
+\frac{2M_g r^7}{r^8+b}[1-\HH(r/\ell)]\\
&+\frac{\zeta Cr^{10}(\ell^4-3r^4)}
{128(r^8+b)(r^4+\ell^4)^2}.
\end{aligned}
\label{eq:lapse}
\end{equation}
The spacetime is asymptotically flat, with ADM mass $\MADM$ and quadratic magnetic charge coefficient $C/4$ fixed by eq.~\eqref{eq:scales}.

For $\gamma,b>0$, direct differentiation of eq.~\eqref{eq:lapse}, using eq.~\eqref{eq:H}, gives $f(0)=1$ and $f'(0)=f''(0)=0$. The Ricci scalar, Kretschmann scalar, and other algebraic quadratic curvature invariants are bounded and vanish at the center.

The generic branch $\MADM\ne M_g$ nevertheless contains an odd central radial-power term, $-2(\MADM-M_g)r^7/b$, which restricts the smoothness of its Cartesian extension. The distinction between algebraic curvature regularity and differentiability is discussed in ref.~\cite{AntonelliSebastianutti2026}. For the present metric, direct application of $\Box\psi=r^{-2}(r^2f\psi')'$ to its Ricci scalar gives $\Box^3R\sim103680(\MADM-M_g)/(br)$ as $r\to0^+$. Thus an independent ADM mass is compatible with bounded algebraic curvature, but does not establish smoothness to all derivative orders.

The choice $\MADM=M_g$, equivalently $M_0=0$, removes the odd central term. The remaining lapse is analytic in $r^2$ and admits a smooth local metric extension. This local result does not establish global geodesic completeness.

There is a definite obstruction to extending the monopole fields smoothly through an ordinary center. If $F$ were a smooth closed two-form on a ball $B^3$ with boundary $S^2$, Stokes' theorem would give $4\pi P=\int_{S^2}F=\int_{B^3}\dd F=0$, and likewise $P_d=0$ for $B$. Nonzero magnetic flux therefore precludes a smooth, source-free Abelian extension on such a ball. It requires a magnetic source, a different core description, or a change of topology if a complete smooth gauge configuration is sought. This is distinct from regularity of the metric and effective stress~\cite{Bronnikov2001}; the present magnetic solution is defined for $r>0$.

Switching off the curvature interaction ($\lambda=0$) recovers the minimally coupled two-field model, whose regular branch requires $\MADM=M_g$. The mixed nonlinear term survives if $\varepsilon PP_d\ne0$; setting $\varepsilon=0$ further recovers the known rational magnetic NED geometry~\cite{Ma2015,Kruglov2020,Kruglov2022}. Taking both $\gamma$ and $\lambda$ to zero at fixed ADM mass, charges, and $r>0$ yields the Reissner--Nordstr\"om geometry with charge coefficient $C/4$. This limit is nonuniform at the center, whereas setting only $\gamma=0$ retains the curvature interaction.

Setting $P_d=0$ or $P=0$ eliminates the explicit $XY$ term in eq.~\eqref{eq:gaugeL} and selects the corresponding single-field sector. Removing both magnetic fluxes yields the Schwarzschild solution.

At fixed $C$ and couplings, redistributing flux between the sectors can change $\zeta$ in eq.~\eqref{eq:lapse}, while leaving the scales $\ell,b$ and quadratic charge coefficient unchanged. When $\varepsilon=0$, this additional dependence disappears, although nonlinear interactions contained in $W$ remain.

On the monopole ansatz, $\varepsilon XY=\zeta W^2$, so eq.~\eqref{eq:gaugeL} becomes a function of $W$ with a charge-dependent coefficient $\zeta$. A suitably chosen single-field NED response can reproduce an individual geometry. This background identity does not equate the full covariant two-field actions or their perturbations, and geometry alone does not uniquely identify the hidden sector.

\section{Horizons and thermodynamics}
\label{sec:horizons}

\subsection{Horizon structure, temperature, and extremality}
\label{subsec:horizon_structure}

At fixed magnetic charges and couplings, the condition $f(r_h)=0$ in eq.~\eqref{eq:lapse} parameterizes a family of solutions by the horizon radius. We denote the resulting mass--radius relation by $\MADM(r_h)$:
\begin{equation}
\begin{aligned}
\MADM(r_h)={}&\frac{r_h}{2}+\frac{b}{2r_h^7}
+M_g[1-\HH(r_h/\ell)]\\
&+\frac{\zeta Cr_h^3(\ell^4-3r_h^4)}
{256(r_h^4+\ell^4)^2}.
\end{aligned}
\label{eq:horizonmass}
\end{equation}
The ADM mass is constant within each spacetime; varying $r_h$ in eq.~\eqref{eq:horizonmass} compares different solutions at fixed charges and couplings. The event horizon is the largest positive root of the lapse. For $b>0$, $\MADM(r_h)$ diverges at both radial endpoints, so its global minimum determines the threshold mass for horizon formation.

With time normalized at infinity, the Hawking temperature is $T_H=f'(r_h)/(4\pi)$~\cite{Hawking1975}. Differentiating eq.~\eqref{eq:lapse} and using eqs.~\eqref{eq:master}, \eqref{eq:rhog}, and~\eqref{eq:horizonmass} gives
\begin{equation}
T_H=
\frac{1-\dfrac{7b}{r_h^8}
-\dfrac{Cr_h^2}{4(r_h^4+\ell^4)}
-\dfrac{\varepsilon\gamma P^2P_d^2r_h^6}{2(r_h^4+\ell^4)^3}}
{4\pi r_h(1+b/r_h^8)}.
\label{eq:temperature}
\end{equation}
We use the outer branch, where $f'(r_h)>0$ away from extremality. Since eq.~\eqref{eq:rhog} gives $\rho_g>0$, nonnegative outer-horizon temperature implies $r_h^8>7b$.

An extremal horizon obeys $f(r_e)=f'(r_e)=0$. Its mass is $M_{\mathrm{ext}}=\MADM(r_e)$ from eq.~\eqref{eq:horizonmass}, at a radius satisfying the zero-temperature condition from eq.~\eqref{eq:temperature}:
\begin{equation}
1-\frac{7b}{r_e^8}
-\frac{Cr_e^2}{4(r_e^4+\ell^4)}
-\frac{\varepsilon\gamma P^2P_d^2r_e^6}{2(r_e^4+\ell^4)^3}=0.
\label{eq:extremal}
\end{equation}
For an ordinary merger of an inner and an outer horizon, one also requires $f''(r_e)>0$. This selects a local minimum of $\MADM(r_h)$ in eq.~\eqref{eq:horizonmass}; higher-order roots require separate treatment. In the Reissner--Nordstr\"om limit described in section~\ref{sec:solution}, eq.~\eqref{eq:extremal} gives $r_e=M_{\mathrm{ext}}=\sqrt C/2$.

At fixed $C,\gamma,\lambda$, the density in eq.~\eqref{eq:rhog} satisfies $\partial\rho_g/\partial\zeta=\gamma C^2r^4/[2(r^4+\ell^4)^3]>0$. Its positive exterior energy contribution increases $\MADM(r_h)$ in eq.~\eqref{eq:horizonmass} at every $r_h$, thereby increasing the minimum mass for horizon formation. For a simple inner--outer pair, increasing $\zeta$ at fixed ADM mass moves the inner root outward and the outer root inward until they merge.

For $\alpha=0$, $\varepsilon=1$, $\gamma/C=0.01$, and $\lambda/C^2=10^{-4}$, compare the visible-only configuration $P=\sqrt C$, $P_d=0$ ($\zeta=0$) with the balanced configuration $P=P_d=\sqrt{C/2}$ ($\zeta=1/4$). Their extremal masses are respectively $M_{\mathrm{ext}}/\sqrt C=\numMeVisible$ and $\numMe$. At the common mass $\MADM/\sqrt C=0.504$, the visible-only solution has horizons at $r_-/\sqrt C=\numrminusCompare$ and $r_+/\sqrt C=\numrplusCompare$, while the balanced solution is horizonless. An intermediate allocation gives a double horizon at $\zeta_{\mathrm{crit}}=\numzetacrit$ and $r_e/\sqrt C=\numrecrit$. These charge assignments obey eq.~\eqref{eq:scales} and keep $C$ and all couplings fixed.

The two-horizon versus horizonless contrast persists for ADM masses between the two extremal values above. Other parameter branches can have additional stationary points and require separate checks.

For the balanced configuration with $\gamma/C=0.01$ and $\lambda/C^2=10^{-4}$, the constrained mass is $M_g/\sqrt C=\numMg$, below $M_{\mathrm{ext}}/\sqrt C=\numMe$. Its smooth-center member is therefore horizonless; the preceding charge-redistribution comparison uses the independent-mass family with $M_0\ne0$. With $\alpha=0$, $\varepsilon=1$, $P=P_d=\sqrt{C/2}$, and $\MADM=M_g$, the choice $\gamma/C=10^{-3}$ and $\lambda/C^2=10^{-6}$ yields a smooth-center black hole. Equations~\eqref{eq:mu}--\eqref{eq:extremal} give $\MADM/\sqrt C=\numMgsmooth$ and two horizons at $r_-/\sqrt C=\numrminussmooth$ and $r_+/\sqrt C=\numrplussmooth$. The gauge-field obstruction in section~\ref{sec:solution} still applies.

For the entropy and exterior energy tests below, we also use the balanced reference solution with $\gamma/C=0.01$, $\lambda/C^2=10^{-4}$, and $\MADM/\sqrt C=1$. Equations~\eqref{eq:horizonmass} and~\eqref{eq:temperature} give $r_h/\sqrt C=\numrplus$ and $T_H\sqrt C=\numTh$.

\subsection{Wald entropy and the first law}
\label{sec:thermodynamics}

For a stationary nonextremal horizon, the Wald--Iyer prescription uses the derivative of the full covariant Lagrangian with respect to the Riemann tensor~\cite{Wald1993,Iyer1994}:
\begin{equation}
S_{\mathrm W}=-2\pi\int_{\mathcal B}\dd^2x\,\sqrt h\,
\frac{\partial(\mathcal L_{\mathrm{tot}}/16\pi)}
{\partial R_{\mu\nu\rho\sigma}}
\hat\epsilon_{\mu\nu}\hat\epsilon_{\rho\sigma}.
\label{eq:Wald}
\end{equation}
Here $\mathcal B$ is a horizon cross-section and the binormal satisfies $\hat\epsilon_{\mu\nu}\hat\epsilon^{\mu\nu}=-2$. The derivative is evaluated from the full covariant action in eqs.~\eqref{eq:action}--\eqref{eq:curvatureL}, with the metric and gauge fields held fixed.

The Riemann derivative in eq.~\eqref{eq:Wald} is $[g^{\mu[\rho}g^{\sigma]\nu}+\Pi^{\mu\nu\rho\sigma}]/(16\pi)$, where $\Pi$ is given in eq.~\eqref{eq:Pi}. For the magnetic fields in eq.~\eqref{eq:magnetic}, $\mathcal K$ and $\mathcal P$ have only angular components. The Ricci-tensor and explicit Riemann-tensor terms therefore vanish in the time--radial binormal contraction. The remaining contraction is $-(1-\lambda W_h^2/4)/(8\pi)$.

Using $W_h=2C/r_h^4$ from eq.~\eqref{eq:scales} and $A_h=4\pi r_h^2$ in eq.~\eqref{eq:Wald} gives
\begin{equation}
S_{\mathrm W}=\frac{A_h}{4}
\left(1-\frac{\lambda C^2}{r_h^8}\right)
=\pi r_h^2-\frac{\pi b}{3r_h^6}.
\label{eq:entropy}
\end{equation}
The entropy is positive when $r_h^8>b/3$. The stronger bound $r_h^8>7b$ obtained from eq.~\eqref{eq:temperature} guarantees this positivity on the outer branch. Equation~\eqref{eq:entropy} extends to an extremal branch by a continuous stationary limit. The mixed nonlinear interaction in eq.~\eqref{eq:gaugeL} contains no curvature and contributes to the entropy indirectly through its effect on the horizon radius. Setting $b=0$ restores $S_{\mathrm W}=A_h/4$, including when $\varepsilon\ne0$.

At fixed magnetic charges and couplings, differentiating eq.~\eqref{eq:horizonmass}, using eqs.~\eqref{eq:H} and~\eqref{eq:rhog}, gives $\dd\MADM(r_h)/\dd r_h=[1-7b/r_h^8-r_h^2\rho_g(r_h)]/2$. Differentiating eq.~\eqref{eq:entropy} gives $\dd S_{\mathrm W}/\dd r_h=2\pi r_h(1+b/r_h^8)$. Combining these identities with the temperature in eq.~\eqref{eq:temperature} establishes
\begin{equation}
\left.\dd\MADM\right|_{P,P_d,\alpha,\gamma,\varepsilon,\lambda}
=T_H\left.\dd S_{\mathrm W}\right|_{P,P_d,\alpha,\gamma,\varepsilon,\lambda}.
\label{eq:firstlaw}
\end{equation}
Equation~\eqref{eq:firstlaw} holds on the family with independent $M_0$. On the smooth-center branch $M_0=0$ with $b>0$, fixed charges and couplings fix $M_g$ and $\MADM$; the regular $b=0$ branch has the same mass constraint. Neither admits an independent fixed-charge, fixed-coupling mass variation. The Wald entropy in eq.~\eqref{eq:entropy} still applies to each stationary solution. Charge work terms already occur in the minimally coupled visible--hidden theory~\cite{RogatkoWojnar2018,Rogatko2020}. Here, variations of magnetic charges or couplings require their corresponding conjugate terms, which are not determined by the restricted identity.

For the $\MADM/\sqrt C=1$ example in subsection~\ref{subsec:horizon_structure}, substituting its outer radius into eq.~\eqref{eq:entropy} gives $S_{\mathrm W}/C=\numSw$.

\section{Effective energy conditions}
\label{sec:energy}

Geometric energy conditions concern the complete tensor in eq.~\eqref{eq:Einstein}, including the curvature interaction. On the magnetic solution its mixed components are $(\Teff)^\mu{}_\nu=\operatorname{diag}(-\rho,p_r,p_t,p_t)$. Equations~\eqref{eq:Einstein} and~\eqref{eq:twofunction}, with $\sigma=1$, give
\begin{equation}
\rho=\frac{2m'}{r^2},\qquad
p_r=-\rho,\qquad
p_t=-\frac{m''}{r}.
\label{eq:stress}
\end{equation}
Primes denote differentiation with respect to areal radius. The radial null energy condition (NEC) is saturated, and the degenerate time--radial block permits the same eigenvalue tests on either side of a horizon.

Writing $\mathcal A(r)=r^8/(r^8+b)$ and using the definition of $\mu$ in section~\ref{sec:solution}, eqs.~\eqref{eq:master} and~\eqref{eq:stress} give the exact total density
\begin{equation}
\rho(r)=\mathcal A(r)\rho_g(r)
+\frac{16br^5\mu(r)}{(r^8+b)^2}.
\label{eq:rhoeff}
\end{equation}
The gauge pressures follow from eq.~\eqref{eq:Tg}: $p_{r,g}=-\rho_g$ and $p_{t,g}=\Lg/2-X\mathcal L_{g,X}-Y\mathcal L_{g,Y}-Z\mathcal L_{g,Z}$. Evaluating eq.~\eqref{eq:Tc} gives $p_{r,c}=-\rho_c$ and
\begin{equation}
\rho_c=\frac{2b}{r^{11}}(8m-rm'),\qquad
p_{t,c}=\frac{b}{r^{11}}(r^2m''-16rm'+72m).
\label{eq:curvaturestress}
\end{equation}
Thus $\rho=\rho_g+\rho_c$ and $p_t=p_{t,g}+p_{t,c}$; substituting eq.~\eqref{eq:master} reproduces eq.~\eqref{eq:rhoeff}. If $\MADM\ge M_g$, then $0\le\mu\le\MADM$ and $\rho>0$ for $r>0$. However, the flat core has $\rho(0)=0$ while the Maxwell tail is positive. With $p_r=-\rho$, an everywhere nonnegative $\rho+p_t$ in eq.~\eqref{eq:stress} would require a nonincreasing density, which is incompatible with these limits. The NEC must therefore fail somewhere; its exterior validity requires a separate test.

Assume $\MADM\ge M_g$, $0\le\zeta<1$, and $r_h>\ell$ on the outer branch. The bound $r_h^8>7b$ from eq.~\eqref{eq:temperature} also fixes the signs of the curvature terms used below. Put $u_h=b/r_h^8$ and $\chi_h=\ell^4/r_h^4$. Combining eqs.~\eqref{eq:rhog}, \eqref{eq:stress}, and~\eqref{eq:rhoeff}, the gauge margin obeys $\rho_g-p_{t,g}\ge\gamma C^2(1-\zeta)r^8/(r^4+\ell^4)^4$. Keeping this gauge margin and discarding the other nonnegative terms in $\rho-p_t$, its potentially negative curvature contribution is bounded below by $-56b\MADM/r^{11}$ using $0\le\mu\le\MADM$. Bounding the remaining positive radial factors by their horizon values ensures $\rho-p_t\ge0$ for every $r\ge r_h$ if
\begin{equation}
56b\MADM\le
\frac{\gamma C^2(1-\zeta)r_h^3}
{(1+u_h)(1+\chi_h)^4}.
\label{eq:DECbound}
\end{equation}
For $r>\ell$, the gauge pressure also obeys $p_{t,g}\ge\rho_g(r^4-\ell^4)/(r^4+\ell^4)$. The remaining curvature contribution to $p_t$ consists of $-8br^8\rho_g/(r^8+b)^2$ and a term proportional to $(9r^8-7b)\mu$, which is nonnegative on the outer branch. The same equations give the lower bound on tangential pressure $p_t\ge\mathcal A\rho_g[(1-\chi_h)/(1+\chi_h)-8u_h/(1+u_h)]$. It is nonnegative throughout the exterior when
\begin{equation}
\frac{1-\chi_h}{1+\chi_h}\ge\frac{8u_h}{1+u_h}.
\label{eq:SECbound}
\end{equation}
Under the stated hypotheses, eqs.~\eqref{eq:DECbound} and~\eqref{eq:SECbound} imply $0\le p_t\le\rho$ for every $r\ge r_h$. Together with $p_r=-\rho$, this establishes the null, weak, dominant, and strong effective energy conditions throughout the exterior. Both the $\MADM/\sqrt C=1$ reference solution and the smooth-center black-hole example in subsection~\ref{subsec:horizon_structure} satisfy these hypotheses and bounds, despite unavoidable interior NEC violation. The bounds are sufficient; their failure does not by itself establish a violation.

These effective inequalities do not establish the characteristics or stability of coupled gauge--metric perturbations~\cite{Russo2024}. The coefficient of $R$ in the action, $1-\lambda W^2/4=1-b/(3r^8)$, changes sign inside the horizon, but its sign alone is not a ghost criterion: the Ricci-tensor and Riemann-tensor interactions also contribute to the kinetic matrix. Establishing perturbative viability requires the full coupled analysis.

\section{Conclusion}
\label{sec:conclusion}

The visible--hidden rational gauge model with the chosen quasitopological interaction admits an integrable magnetic metric equation and a Gauss hypergeometric lapse. The curvature operator and minimally coupled rational-NED limit have known single-field origins; the two-field construction isolates an additional dependence on magnetic charge composition. At fixed ADM mass, quadratic charge, and couplings, redistributing the flux produces a horizon merger and can remove the horizons. An individual geometry can also be reproduced by a suitable single-field response, so this effect does not uniquely identify a hidden sector.

For positive nonlinear and curvature couplings, the generic mass branch has a flat center with bounded algebraic curvature, while $\Box^3R$ diverges unless $\MADM=M_g$. This mass relation yields a smooth local metric center, and an explicit member of the constrained branch has two horizons. Nonzero magnetic flux nevertheless obstructs a smooth, source-free Abelian extension through an ordinary center. The regular rational-NED mass constraint and the Reissner--Nordstr\"om limit at fixed positive radius are recovered when the relevant couplings are removed.

The effective null condition fails somewhere in the interior, whereas sufficient bounds establish all four standard conditions outside the horizons of the two reported examples. The Wald entropy has a negative curvature correction and obeys the exact restricted first law on the independent-mass family. Nontrivial variations of the smooth-center branch require charge or coupling work terms. Perturbative stability, global geodesic extension, and a smooth gauge completion with additional structure remain open.

\section*{Data availability}
The study uses no observational or experimental data.

\bibliographystyle{JHEP}
\bibliography{references}
\end{document}